\documentclass[a4paper,american,floatfix,pdftex,superscriptaddress,twoside,%
aip,jcp,%
reprint,
]{revtex4-2}%

\usepackage[T1]{fontenc}
\usepackage{multirow}
\usepackage{graphicx}
\usepackage[utf8]{inputenc}
\usepackage{hyperref, hypernat}
\usepackage{amsmath}
\usepackage[normalem]{ulem}
\usepackage{color}
\usepackage{todonotes}
\usepackage{amssymb}
\usepackage{xstring}

\usepackage{booktabs}
\usepackage{siunitx}

\graphicspath{{./figures/}} % define figure directory
\usepackage{tabularx}
\usepackage{longtable}
\usepackage{booktabs}
\usepackage{xcolor} % for custom colors (optional)

\usepackage[boxed]{algorithm2e}
\usepackage{minted}

\newcommand{\refcite}[1]{%
  \IfSubStr{#1}{,}{Refs.~\onlinecite{#1}}{Ref.~\onlinecite{#1}}%
}

\newcommand{\theochem}{\affiliation{Institute for Theoretical Chemistry, University of Stuttgart, Pfaffenwaldring 55, 70569 Stuttgart, Germany}}%

\newcommand{\ayemail}{\email[Email:~]{andrey.yachmenev@theochem.uni-stuttgart.de}}%

\begin{document}

\title{Nuclear spins as coherent references for molecular chirality}

\author{Andrey Yachmenev}\ayemail\theochem %

\begin{abstract}
We demonstrate a mechanism by which nuclear spins mediate absolute enantioselectivity in coherent molecular emission.
Nuclear hyperfine and Zeeman interactions generate an enantiomer-even electric dipole response that interferes with the enantiomer-odd response of microwave three-wave mixing.
This quantum interference converts molecular handedness, conventionally encoded in the phase of the emitted radiation, into a measurable spectral intensity difference that reverses sign with the magnetic field.
Quantum dynamics simulations of valinol predict a relative intensity difference of 28~\% for the strongest hyperfine component at a magnetic field of 2~mT, and close to 200~\% for a weaker component, for which the signal of one enantiomer nearly vanishes.
The effect relies on nuclear quadrupole coupling, which links the nuclear spin to molecular rotation.
The interference contribution to the intensity is linear in enantiomeric excess and requires no phase-sensitive detection, offering a means of detecting chirality in nearly racemic mixtures.
These results provide a microscopic mechanism for absolute enantioselectivity under a falsely chiral influence and establish an intensity-based approach to assigning absolute molecular configuration.
\end{abstract}

\date{\today}

\maketitle

Molecular chirality is the property of molecules that exist in two nonsuperimposable mirror-image configurations, called enantiomers.
Enantiomers can behave differently when interacting with other chiral entities, an effect known as enantioselectivity.
This behavior is determined not only by static molecular structure and charge distribution, but also by more subtle dynamic effects, such as spin polarization and transient charge reorganization accompanying the interaction of chiral molecules~\cite{Vardi_PNAS120_2023, Lu_JPCL14_2023, Kapon_Chem7_2021, BanerjeeGhosh_JACS142_2020, Bloom_PCCP22_2020, BanerjeeGhosh_Science360_2018, Naaman_Chimia72_2018, Kumar_PNAS114_2017}.

Because spins and magnetic fields are odd under time reversal, the distinction between true and false chirality becomes central~\cite{Kishine_IsrJChem62_2022, Barron_IsrJChem61_2021, Barron_ChemSocRev15_1986}.
A truly chiral influence is interconverted with its mirror image by spatial inversion but not by time reversal combined with any proper spatial rotation, whereas a falsely chiral influence is interconverted by both.
Truly chiral influences, such as a magnetic field collinear with light propagation, can induce absolute enantioselectivity, as demonstrated in magnetochiral dichroism and photochemistry~\cite{Rikken_Nature405_2000, Rikken_Nature390_1997}.
In contrast, falsely chiral influences, such as collinear electric and magnetic fields~\cite{Barron_Magnetochem6_2020}, can induce absolute enantioselectivity only under nonequilibrium conditions~\cite{Barron_CPL135_1987, Barron_JACS108_1986}.
Identifying microscopic mechanisms that realize this symmetry principle and translating them into measurable observables remain important problems in the research of molecular chirality.

Coherent molecular spectroscopy offers a particularly direct means of exploring these mechanisms~\cite{}.
In microwave three-wave mixing (M3WM)~\cite{Sun_JACS148_2026, Bergogtz_JPCL16_2025, Sun_JPCL14_2023, Koumarianou_CommChem5_2022, Patterson_PRL111_2013, Patterson_Nature497_2013}, two orthogonally polarized microwave pulses induce coherent electric dipole emission polarized along the third, mutually orthogonal axis.
The leading chiral signal is proportional to a product of three electric dipole matrix elements that changes sign under spatial inversion (enantiomer-odd).
Consequently, opposite molecular enantiomers emit radiation with a relative phase shift of $\pi$ but identical spectral intensities.
Molecular handedness is thus encoded in the phase, and its assignment requires a calibrated phase reference together with the computed sign of the triple dipole product.
Alternatively, chiral tagging converts enantiomers into diastereomers with distinct rotational spectra\cite{Neill_AnalSciAdv4_2023, Domingos_ChemSci11_2020}.
Converting handedness into an intensity observable instead requires a coherent reference with different symmetry properties that couples to the same emission transition.

Here, we identify nuclear spins as a source of such internal coherent reference.
Nuclear hyperfine interactions couple nuclear spin to molecular rotation, allowing a weak static magnetic field to modify the coherent electric dipole response through the nuclear Zeeman interaction.
This lifts the degeneracy of the magnetic sublevels, whose contributions otherwise partially cancel in the ensemble M3WM signal~\cite{Leibscher_ComPhys5_2022, Leibscher_JCP151_2019}.
We consider a variant of M3WM in which the second microwave pulse is replaced by a static electric field that induces Stark mixing between the rotational states.
When a magnetic field is applied parallel to this static field, the reduced symmetry permits an additional enantiomer-even contribution to the emission polarized perpendicular to both the microwave and the static electric fields.
Quantum interference between this magnetic contribution and the conventional enantiomer-odd response produces different free induction decay (FID) amplitudes and spectral intensities for opposite enantiomers.
Reversing the magnetic field reverses the sign of the interference contribution, establishing a direct connection between molecular handedness and a controllable external field.
A complementary strategy has been proposed~\cite{Buckingham_ChemPhys324_2006} and recently demonstrated~\cite{Wadhwa_AdvMat36_2024} in liquid-state NMR, where electric fields enable chirality-sensitive nuclear magnetic responses.

We demonstrate and quantify this mechanism through quantum dynamics simulations of valinol, a chiral molecule with a quadrupolar $^{14}$N nucleus, which has recently been studied experimentally by M3WM~\cite{Bergogtz_JPCL16_2025}.
The simulations predict relative intensity differences of 28~\% for the strongest hyperfine component at a magnetic field of 2~mT, and close to 200~\% for a weaker component.
Furthermore, the magnetic response remains finite in a racemic ensemble.
Its interference with the chiral response therefore yields an intensity observable that is linear in signed enantiomeric excess, in contrast to the quadratic dependence of the conventional M3WM intensity.
Our results show that nuclear spins can serve as magnetically controllable coherent references for molecular chirality, providing a route to intensity-based absolute configuration determination and to probing weak enantioselective effects.

%%%%%%%%%%%%%%%%%%%%%%%%%%%%%%%%%%%%%%%%%%

We first examine the magnetic-field influence on the chiral signal using a three-level model with a closed rotational cycle, $|1\rangle\rightarrow |2\rangle \rightarrow |3\rangle \rightarrow |1\rangle$.
Starting from $|1\rangle$, a $\pi/2$ pulse $\mathbf{E}_1(t)$ creates an equal coherent superposition of $|1\rangle$ and $|2\rangle$.
In conventional M3WM, a second, orthogonally-polarized $\pi$ pulse then transfers the $|2\rangle$ amplitude to $|3\rangle$, establishing coherence between $|1\rangle$ and $|3\rangle$.
Here, the second pulse is replaced by a static electric field $\mathbf{E}_\text{dc}$ orthogonal to $\mathbf{E}_1$, which is switched on before the pulse and switched off before detection.
The static field mixes $|2\rangle$ with $|3\rangle$, chosen as near-degenerate asymmetry-doublet partner states~\cite{Patterson_Nature497_2013}, so that the $|1\rangle\leftrightarrow|2\rangle$ coherence created by $\mathbf{E}_1$ borrows part of the $|1\rangle\leftrightarrow|3\rangle$ transition moment.
This coherence produces an enantiomer-dependent FID at the frequency $\omega_{12}$ along the detection axis $\alpha$, orthogonal to both excitation fields.

Within the rotating-wave approximation, the excitation by $\mathbf{E}_1$ can be described by the two-level propagator
\begin{equation}
U_{ij}(t) =
\left(\begin{array}{cc}
C_{ij}(t) & iS_{ij}^*(t) \\
iS_{ij}(t) & C_{ij}^*(t)
\end{array}\right),
\end{equation}
with
\begin{align}\label{eq:c_ij}
C_{ij}(t) &= \cos(\tilde{\Omega}_{ij} t/2) + i\,\frac{\Delta_{ij}}{\tilde{\Omega}_{ij}}\sin(\tilde{\Omega}_{ij} t/2), \\ \label{eq:s_ij}
S_{ij}(t) &= \frac{\Omega_{ij}}{\tilde{\Omega}_{ij}}\sin(\tilde{\Omega}_{ij} t/2),
\end{align}
where $\Omega_{ij} = \langle j|\boldsymbol{\mu}\cdot\mathbf{E}_0|i\rangle/\hbar$ is the Rabi frequency, $\mathbf{E}_0$ is the electric field amplitude, $\Delta_{ij}$ is the detuning of the transition from the driving angular frequency, and $\tilde{\Omega}_{ij} = \sqrt{|\Omega_{ij}|^2 + \Delta_{ij}^2}$ is the generalized Rabi frequency.
Under spatial inversion, the electric dipole matrix elements reverse sign, thus making $C_{ij}$ enantiomer-even and $S_{ij}$ enantiomer-odd.

The static electric field produces the Stark-mixed state $|\tilde 2\rangle = |2\rangle + \xi|3\rangle$ with $\xi = \langle 3|\boldsymbol{\mu}\cdot\mathbf{E}_\text{dc}|2\rangle/\hbar\omega_{23}$.
The field $\mathbf{E}_1$ drives the $|1\rangle\rightarrow|\tilde 2\rangle$ transition with the Rabi frequency $\Omega_{1\tilde 2} = \Omega_{12} + \xi^*\Omega_{13}$.
After a pulse of duration $\tau_1$, the static field is switched off adiabatically.
%with respect to $\omega_{23}$.
% Neglecting the weak off-resonant excitation of $|3\rangle$,
The subsequent field-free evolution gives the dipole expectation value along the detection axis $\alpha$,
\begin{align}\label{eq:mu}
\langle \mu_\alpha(t) \rangle = 2\text{Re}\big[\, i\, C_{1\tilde 2}^* S_{1\tilde 2}\, \mu_{12}\, e^{-i\omega_{12}t} \big],
\end{align}
where $\mu_{12}=\langle 1|\mu_\alpha|2\rangle$, and $C_{1\tilde 2}$ and $S_{1\tilde 2}$ are given by Eqs.~(\ref{eq:c_ij}) and (\ref{eq:s_ij}) for the $|1\rangle\rightarrow|\tilde 2\rangle$ transition, evaluated at $\tau_1$.
Expanding $C_{1\tilde 2}^* S_{1\tilde 2}$ in powers of $\xi$, the zero-order term depends only on $\Omega_{12}$.
Together with $\mu_{12}$, it gives an enantiomer-even contribution describing the ordinary FID of the $|1\rangle\leftrightarrow|2\rangle$ transition, polarized along $\mathbf{E}_1$.
The first-order correction involves $\xi^*\Omega_{13} \propto (\boldsymbol{\mu}_{23}\cdot\mathbf{E}_\text{dc})(\boldsymbol{\mu}_{31}\cdot\mathbf{E}_1)/\omega_{23}$.
Combined with $\mu_{12}$, this correction contains the chiral triple product and is enantiomer-odd.
Through Stark mixing, the $|1\rangle\leftrightarrow|2\rangle$ coherence thus borrows the $|1\rangle\leftrightarrow|3\rangle$ transition moment, producing a chiral signal at $\omega_{12}$ that scales linearly with $E_\text{dc}$.

For a single magnetic sublevel $m$, the enantiomer-even response can also have a component along $\alpha$, but these contributions cancel between $\pm m$ in an isotropic ensemble.
Reflection in the excitation plane of $\mathbf{E}_1$ and $\mathbf{E}_\text{dc}$ leaves both fields unchanged while exchanging enantiomers, reversing $\mu_\alpha$, and changing $m$ to $-m$.
The transverse signal is therefore enantiomer-odd, with an exact $\pi$ phase difference between enantiomers.

A static magnetic field $\mathbf{B}_0 \parallel \mathbf{E}_\text{dc}$ breaks this reflection symmetry.
The polar vector $\mathbf{B}_0 \times \mathbf{E}_1$ lies along the detection axis $\alpha$ and supports a response governed by enantiomer-even molecular invariants.
Nuclear quadrupole coupling provides a microscopic mechanism by coupling nuclear spin to molecular rotation and splitting rotational levels into hyperfine states $|F,m_F\rangle$.
The nuclear Zeeman interaction lifts the degeneracy between opposite magnetic sublevels $\pm m_F$, making their excitation pathways non-equivalent and allowing an enantiomer-even transverse contribution to survive the sum over sublevels.
This magnetic contribution contains two electric dipole factors and one Zeeman interaction.
It is therefore enantiomer-even and linear in $B_0$ at weak fields.
It originates from the same $|1\rangle\leftrightarrow|2\rangle$ coherence, because the Zeeman interaction rotates part of the ordinary FID polarization from $\mathbf{E}_1$ into $\alpha$.
The magnetic and chiral contributions thus share the frequency $\omega_{12}$ and appear as first-order corrections in $B_0$ and $E_\text{dc}$, respectively.
Their interference produces enantiomer-dependent FID amplitudes.

%%%%%%%%%%%%%%%%%%%%%%%%%%%%%%%%%%%%%%%%%%

We demonstrate and quantify the effect through quantum-dynamics simulations of valinol.
The field-free hyperfine states are described by a rigid-rotor Hamiltonian that includes the nuclear quadrupole interaction of the $^{14}$N nucleus,
\begin{align}
  H_0 = H_\text{rot} + \mathbf{Q}(^{14}\text{N})\cdot \mathbf{V}(^{14}\text{N}),
\end{align}
where $\mathbf{Q}$ and $\mathbf{V}$ are the nuclear quadrupole moment and electric field gradient tensors, respectively.
The equilibrium molecular geometry, electric dipole moment, and electric field gradient tensor at the $^{14}$N nucleus were calculated at the CCSD(T)/cc-pVTZ~\cite{Kendall_JCP96_1992, Dunning_JCP90_1989} level of theory using CFOUR~\cite{cfour, Kallay_JCP119_2003}.
% The equilibrium molecular geometry was optimized at the frozen-core CCSD(T)/cc-pVTZ~\cite{Kendall_JCP96_1992, Dunning_JCP90_1989} level of theory using CFOUR~\cite{cfour, Kallay_JCP119_2003}.
% At this geometry, the electric dipole moment and the electric field gradient tensor at the $^{14}$N nucleus were computed with the TPSS functional~\cite{Tao_PRL91_2003} and the decontracted DKH-def2-TZVP basis set~\cite{Pantazis_JCTC_2008, Weigend_PCCP7_2005} using ORCA~\cite{}.
A nuclear quadrupole moment $Q(^{14}\text{N})=20.44$~mb was used~\cite{Pyykko_MolPhys106_2008}.
The hyperfine eigenstates $|l,F,m_F\rangle$ were obtained by diagonalizing $H_0$ in a basis formed by coupling rotational states $|J_{k_a,k_c},m_J\rangle$ and nuclear spin states $|I,m_I\rangle$ to total angular momentum $F$ using Clebsch-Gordan coefficients~\cite{Yachmenev_JCP147_2017}.
Here, $J$ and $I$ are the rotational and nuclear spin angular momentum quantum numbers, respectively, and $F$ is the quantum number of the total angular momentum $\mathbf{F}=\mathbf{J}+\mathbf{I}$.
Their projections onto the laboratory $Z$-axis are denoted by $m_J$, $m_I$, and $m_F$.
The asymmetric-top labels $k_a$ and $k_c$ specify the rotational angular momentum projections in the prolate and oblate symmetric-top limits, respectively, and $l$ distinguishes hyperfine states with the same $F$.

The spin-rotational wavepacket was expanded in these hyperfine eigenstates and propagated with the Hamiltonian
\begin{align}\label{eq:ht}
  H(t) = H_0 &- \mathbf{e}_X\cdot\boldsymbol{\mu}\, E_1 f_1(t)\cos\big(2\pi\nu_1 (t-t_1^\text{on})\big) \\ \nonumber
  &- \mathbf{e}_Z\cdot\boldsymbol{\mu}\,E_\text{dc} f_\text{s}(t) \\ \nonumber
  &+ g_I\mu_N B_0 f_\text{s}(t)\, \mathbf{e}_Z\cdot\mathbf{I},
\end{align}
where $\boldsymbol\mu$ is the electric dipole moment in the laboratory frame, $\mu_N$ is the nuclear magneton, and $\mathbf{I}$ is the $^{14}$N spin operator in units of $\hbar$.
A value of $g_I=0.403761$ for the $^{14}$N nuclear $g$-factor was used~\cite{Stone_AtDatNucDatTab90_2005}.
The microwave pulse, polarized along the laboratory $X$-axis, is specified by its amplitude $E_1$, frequency $\nu_1$, and rectangular envelope $f_1(t)$, which equals one between $t_1^\text{on}$ and $t_1^\text{off}$.
The static electric field $E_\text{dc}$ and magnetic field $B_0$ are both directed along the laboratory $Z$-axis and share the envelope $f_\text{s}(t) = \sigma\big(4(t-t_\text{r})/\tau_\text{r}\big) - \sigma\big(4(t-t_\text{f})/\tau_\text{f}\big)$, where $\sigma(x) = 1/(1+e^{-x})$, and $\tau_\text{r}$ and $\tau_\text{f}$ are the rise and fall times.
The wavepacket was propagated with the Lanczos method implemented in Richmol~\cite{github_richmol, Owens_JCP148_2018, expokit}.
%using a 10~ps time step.
% Before and after the pulse, only the $Z$-directed static fields act, so the Hamiltonian conserves $m_F$, and the wavepacket was propagated by exact diagonalization in each $m_F$ block.
% The field-free FID was evaluated analytically in the hyperfine eigenbasis.
Details of the wavefunction construction and matrix element evaluation are provided in~\onlinecite{Yachmenev_JCP151_2019}.
% A complete documented Python implementation of all calculation steps is available in a public repository~\cite{Yachmenev_three_wave_magnetic}.

We selected the rotational loop formed by the ground state $J_{k_a,k_c}=0_{0,0}$ and the asymmetry doublet $1_{1,1}$, $1_{1,0}$.
%(see \autoref{fig1} in the supplementary information).
The microwave pulse drives the $c$-type $0_{0,0}\rightarrow 1_{1,1}$ transition at 5333.6~MHz and the static field mixes the doublet through the $a$-type $1_{1,1}\leftrightarrow 1_{1,0}$ transition at 419.4~MHz.
Thorough this mixing, the $0_{0,0}\leftrightarrow 1_{1,1}$ coherence borrows the transition moment of the $b$-type to $0_{0,0}\leftrightarrow 1_{1,0}$ transition at 5753.0~MHz.
The small doublet splitting gives considerable Stark mixing already at weak static fields, and the $0_{0,0}$ sublevels have the largest population at the low rotational temperatures of a molecular beam.
The $^{14}$N quadrupole coupling makes the $0_{0,0}$ state unsplit, with a single hyperfine level $F=1$, and splits each $J=1$ level into three hyperfine components $F=0,1,2$.
The initial ensemble populated all three magnetic sublevels $m_F=-1,0,1$ of the $0_{0,0}$, $F=1$ level.
Each initial sublevel was propagated separately, the dipole expectation values were summed with equal weights, and the spectra were obtained from the Fourier transform of the summed signal.
To account for off-resonant excitations outside the loop, the basis included all hyperfine states with $F\leq 4$ built from rotational states with $J\leq 6$.

A single microwave pulse with amplitude $E_1 = 100$~V/cm drove the $0_{0,0}\rightarrow 1_{1,1}$ transition.
Its frequency, $\nu_1 = 5333.6$~MHz, was obtained by averaging over the relevant hyperfine transition frequencies, and its duration, $t_1^\text{off}-t_1^\text{on} = 8.8$~ns, by averaging the corresponding Rabi $\pi/2$-pulse durations.
The static fields, $E_\text{dc} = 20$~V/cm and $B_0$, were switched on with $\tau_\text{r} = 10$~ns ($t_\text{r} = 20$~ns) and reached their plateau at $t_1^\text{on} = 40$~ns.
They were held for 200~ns after the pulse, during which the Zeeman interaction acts on the $0_{0,0}\leftrightarrow 1_{1,1}$ coherence, and then switched off with $\tau_\text{f} = 100$~ns ($t_\text{f} = t_1^\text{off} + 400$~ns).
Both switching times are long compared with the inverse doublet splitting, so the Stark mixing is removed adiabatically before detection.
The FID was recorded for 5~$\mu$s after the fields were switched off.
%, with a 10~ps sampling step.
Calculations were performed for both enantiomers at $B_0 = 0$, $\pm 2$, $\pm 5$, and $\pm 10$~mT.

The symmetry relation between the enantiomeric signals follows from reflection of the fields in the laboratory $XZ$ plane.
The microwave field along $X$ and the static electric field along $Z$ remain unchanged, while the magnetic field along $Z$ reverses sign because it is an axial vector.
Reflection also reverses the detected dipole component $\mu_Y$ and exchanges the molecular enantiomers.
The signals in the two mirror-related arrangements therefore satisfy
\begin{align}\label{eq:muy_symmetry}
  \mu_Y^{(R)}(t, B_0) = -\mu_Y^{(L)}(t, -B_0)
\end{align}
where $\mu_Y^{(R/L)}$ denotes the dipole expectation value for the corresponding enantiomer.
This relation holds to all orders in the applied fields for the Hamiltonian in~\eqref{eq:ht}.

The signals can be decomposed into an enantiomer-odd chiral component $C(t,B_0)$ and an enantiomer-even magnetic component $M(t,B_0)$, as
\begin{align}
  \mu_Y^{(R)}(t,B_0)&= C(t,B_0)+M(t,B_0), \\
  \mu_Y^{(L)}(t,B_0)&= -C(t,B_0)+M(t,B_0).
\end{align}
\eqref{eq:muy_symmetry} implies that the chiral component is even under magnetic-field reversal, $C(t,B_0)=C(t,-B_0)$, while the magnetic component is odd, $M(t, B_0)=-M(t, -B_0)$, and vanishes at $B_0=0$.
In a perturbative description, the leading chiral contribution contains one microwave interaction, $E_1\mu_X$, and one Stark interaction, $E_\text{dc}\mu_Z$, and the detected dipole $\mu_Y$, giving three electric-dipole factors.
The leading magnetic contribution contains one microwave interaction, $E_1\mu_X$, one Zeeman interaction, $g_I\mu_NB_0I_Z$, and the detected dipole $\mu_Y$, giving two electric-dipole factors and one magnetic-field factor.

\begin{figure}
\centering
\includegraphics[width=\linewidth]{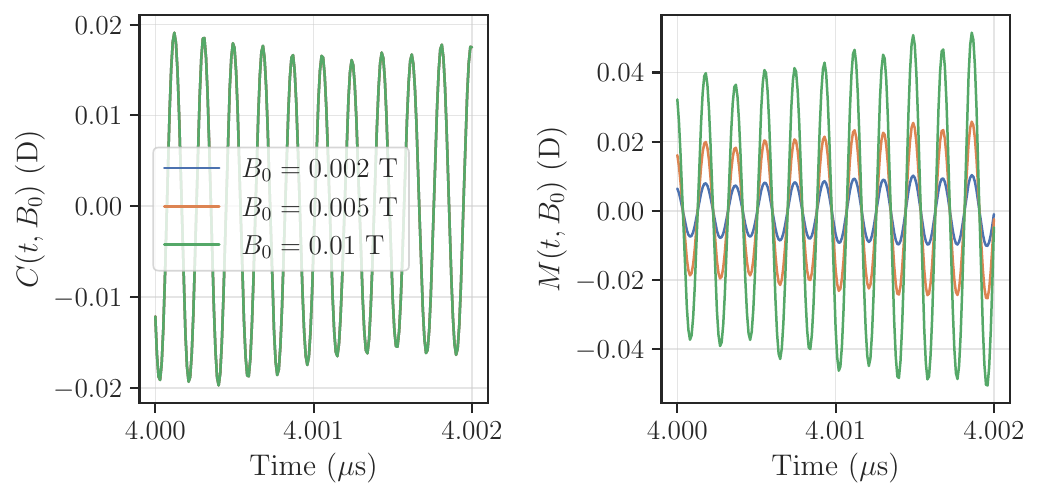}
\caption{
Chiral $C(t,B_0)$ (left) and magnetic $M(t,B_0)$ (right) components of the FID signal $\mu_Y^{(R)}(t)$ of valinol for $B_0 = 0.002$, 0.005, and 0.01~T.
% The signal follows a resonant $\pi/2$ microwave pulse ($E_1 = 100$~V/cm along $X$) on the $0_{0,0}\rightarrow 1_{1,1}$ transition, applied in the presence of the static fields $E_\text{dc} = 20$~V/cm and $B_0$ along $Z$, which are switched off before detection.
The signal is summed over the initial sublevels $m_F=-1, 0, 1$ of $0_{0,0}$, $F=1$, shown in a 2-ns window starting 4 $\mu$s after the static fields were switched off.
$C(t,B_0)$ is nearly independent of $B_0$, while $M(t,B_0)$ grows linearly with $B_0$.
For the $L$ enantiomer, $C(t,B_0)$ changes sign, corresponding to a phase shift of $\pi$, while $M(t,B_0)$ remains unchanged.
}\label{fig1}
\end{figure}

These symmetries allow the two components to be extracted from calculations or measurements for a single enantiomer at opposite magnetic fields, as
\begin{align}
  C(t,B_0)&=\frac{\eta}{2}\left[\mu_Y(t,B_0)+\mu_Y(t,-B_0)\right], \\
  M(t,B_0)&=\frac{1}{2}\left[\mu_Y(t,B_0)-\mu_Y(t,-B_0)\right],
\end{align}
where $\eta=+1$ for the $R$ enantiomer and $\eta=-1$ for the $L$ enantiomer.
\autoref{fig1} shows representative time evolution of $C(t,B_0)$ and $M(t,B_0)$, expressed in debye, at different magnetic field strengths, summed over the $m_F$ sublevels of the initial level $0_{0,0}$, $F=1$.
The chiral traces coincide over the field range shown, consistent with their even symmetry, and the magnetic signal grows linearly with $B_0$, as expected for the leading term of an odd response.

In the frequency domain, the spectral intensities of the two enantiomers are
\begin{align}
  I_{R/L}(\nu,B_0) &= |\widetilde{C}|^2 + |\widetilde{M}|^2 +2\eta\,\text{Re}\left[\widetilde{C}^*\widetilde{M}\right],
\end{align}
where $\widetilde{C}(\nu,B_0)$ and $\widetilde{M}(\nu, B_0)$ are the Fourier transforms of the chiral and magnetic components.
Their even and odd magnetic-field symmetries imply $I_R(\nu,-B_0)=I_L(\nu,B_0)$.
The enantiomeric intensity difference is therefore
\begin{align}\label{eq:deltaI}
  \Delta I(\nu,B_0) = I_R(\nu, B_0)-I_L(\nu, B_0) = 4\text{Re}\left[\widetilde{C}^*\widetilde{M}\right].
\end{align}
Interference between the two components can thus distinguish enantiomers by intensity as well as phase and the difference vanishes at $B_0=0$, where $\widetilde{M}=0$.

\begin{figure}
\centering
\includegraphics[width=\linewidth]{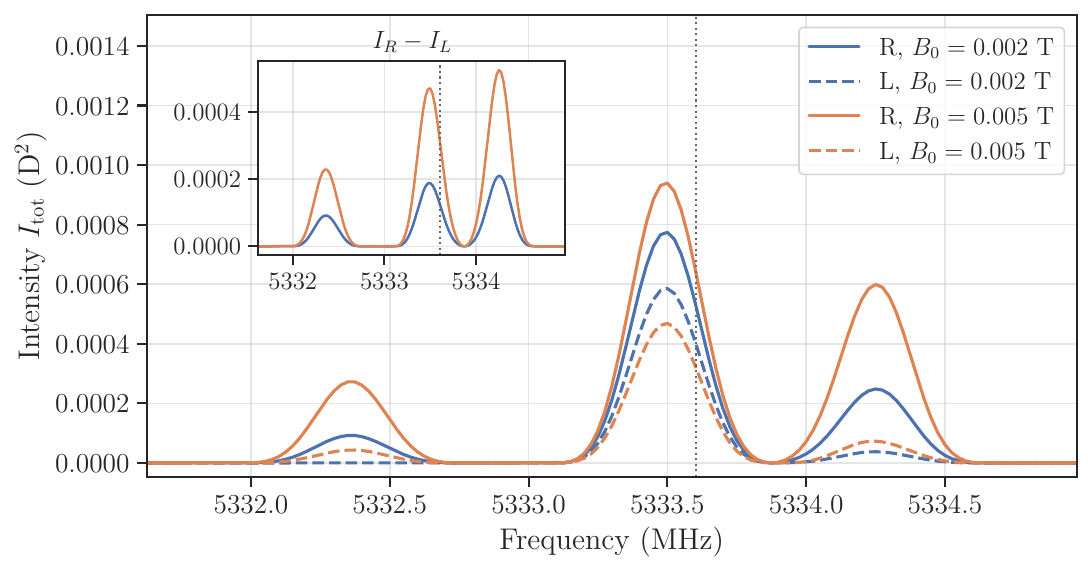}
\caption{
Power spectra $I_\text{tot}(\nu)$ of the FID signal $\mu_Y(t)$ of the $R$ (solid lines) and $L$ (dashed lines) enantiomers of valinol for $B_0 = 0.002$~T and 0.005~T, shown in the region of the $1_{1,1}\rightarrow 0_{0,0}$ hyperfine multiplet.
The FID is summed over the initial sublevels $m_F = -1, 0, 1$ of the $0_{0,0}$, $F=1$ level and recorded for 5~$\mu$s.
The three peaks are the components from the $F = 0$, 2, and 1 levels of $1_{1,1}$ at 5332.4, 5333.5, and 5334.2~MHz.
The inset shows the intensity difference $I_R - I_L$, and the dotted line marks the microwave frequency $\nu_1$.
}\label{fig2}
\end{figure}

\begin{table*}
\centering
\begin{tabular*}{\linewidth}{@{\extracolsep{\fill}}l r r r r r r r r}
\toprule
$F\rightarrow F'$ & $\nu$ (MHz) & $B_0$ (T) & peak $I_R$ (D$^2$) & peak $I_L$ (D$^2$) & peak $\Delta I/\bar{I}$ & int. $I_R$ (D$^2$MHz) & int. $I_L$ (D$^2$MHz) & int. $\Delta I/\bar{I}$\\
\midrule
$1 \rightarrow 0$ & 5332.36
& 0.002 &  $9.24\cdot 10^{-5}$ &  $6.13\cdot 10^{-7}$ & $+197\,\%$ & $2.81\cdot 10^{-5}$ & $2.04\cdot 10^{-7}$ & $+197\,\%$ \\
&& 0.005 & $2.73\cdot 10^{-4}$ & $4.34\cdot 10^{-5}$ & $+145\,\%$ & $8.25\cdot 10^{-5}$ & $1.30\cdot 10^{-5}$ & $+146\,\%$ \\
&& 0.010 &  $7.83\cdot 10^{-4}$ & $3.27\cdot 10^{-4}$ & $+82\,\%$  & $2.37\cdot 10^{-4}$ & $9.81\cdot 10^{-5}$ & $+83\,\%$ \\
$1 \rightarrow 2$ & 5333.49
& 0.002 &  $7.74\cdot 10^{-4}$ &  $5.86\cdot 10^{-4}$ & $+28\,\%$ & $2.34\cdot 10^{-4}$ & $1.76\cdot 10^{-4}$ & $+28\,\%$ \\
&& 0.005 & $9.40\cdot 10^{-4}$ & $4.68\cdot 10^{-4}$ & $+67\,\%$ & $2.85\cdot 10^{-4}$ & $1.40\cdot 10^{-4}$ & $+68\,\%$ \\
&& 0.010 & $1.26\cdot 10^{-3}$ & $3.19\cdot 10^{-4}$ & $+119\,\%$ & $3.84\cdot 10^{-4}$ & $9.46\cdot 10^{-5}$ & $+121\,\%$ \\
$1 \rightarrow 1$ & 5334.25
&0.002 & $2.48\cdot 10^{-4}$ & $3.78\cdot 10^{-5}$ & $+147\,\%$ & $7.54\cdot 10^{-5}$ & $1.13\cdot 10^{-5}$ & $+148\,\%$ \\
&& 0.005 & $5.99\cdot 10^{-4}$ & $7.31\cdot 10^{-5}$ & $+156\,\%$ & $1.81\cdot 10^{-4}$ & $2.14\cdot 10^{-5}$ & $+158\,\%$ \\
&& 0.010 & $1.55\cdot 10^{-3}$ & $5.00\cdot 10^{-4}$ & $+102\,\%$ & $4.68\cdot 10^{-4}$ & $1.49\cdot 10^{-4}$ & $+103\,\%$ \\
\bottomrule
\end{tabular*}
\caption{\label{tab1}
Magnetic-field ($B_0$) dependence of the hyperfine components of the $1_{1,1}\rightarrow 0_{0,0}$ band of valinol, labelled by the hyperfine quantum numbers $F$ of $0_{0,0}$ and $F'$ of $1_{1,1}$, with field-free frequencies $\nu$.
Listed are the maximum spectral intensities $I_R$ and $I_L$ of the $R$ and $L$ enantiomers at $+B_0$ within the window of each component, the intensities integrated over that window, $\int_{\nu_a}^{\nu_b} I(\nu)\,d\nu$, and the relative differences $\Delta I/\bar I$, with $\Delta I = I_R - I_L$ and $\bar I = (I_R + I_L)/2$.
% The windows $[\nu_a,\nu_b]$ are bounded by the midpoints between neighbouring components, 5332.93 and 5333.87~MHz, and by 5331.61 and 5335.00~MHz at the outer edges.
At $-B_0$, the values for $R$ and $L$ are interchanged.
}
\end{table*}

\autoref{fig2} shows the power spectra of both enantiomers at $+B_0$ in the region of the $1_{1,1}\rightarrow 0_{0,0}$ band.
This is the strongest band in the loop and arises from the $0_{0,0}\leftrightarrow 1_{1,1}$ coherence, to which both the chiral and the magnetic responses contribute.
At $+B_0$, the $R$ enantiomer gives the stronger signal for all three hyperfine components, and the difference $I_R-I_L$ grows linearly with $B_0$.
At $-B_0$, the spectra of the two enantiomers are interchanged.
The $1_{1,0}\rightarrow 0_{0,0}$ band at 5753.0~MHz is nearly three orders of magnitude weaker and shows somewhat smaller relative differences.
Its spectra, together with those of the $1_{1,1}\leftrightarrow 1_{1,0}$ band at 419.4~MHz, are provided in the supplementary material.

For either sublevel $m_F=\pm1$ sublevel, the field-even component of $\mu_Y$, from which $\widetilde{C}$ is extracted, reaches 0.1--0.3~debye.
This response is almost entirely enantiomer-even and cancels between $+m_F$ and $-m_F$.
The sum over sublevels therefore retains only the chiral amplitude $\widetilde{C}$, which is 2--4~\% of the value obtained if all sublevel contributions added in phase.
By contrast, the magnetic contributions add nearly in phase, and $\widetilde{M}$ reaches 80--100~\% of the corresponding limit.

\autoref{tab1} lists the peak and integrated intensities, together with their relative differences, for the three hyperfine components.
Because $\widetilde{C}$ is independent of the magnetic field and $\widetilde{M}$ grows linearly with $B_0$, the intensity difference $\Delta I=4\,\text{Re}[\widetilde{C}^*\widetilde{M}]$ grows linearly with $B_0$ and vanishes at zero magnetic field.
The relative difference
\begin{align}\label{eq:rel_diff}
  \frac{\Delta I}{\bar I} = \frac{4r\cos\phi}{1+r^2}, \qquad r=\frac{|\widetilde{M}|}{|\widetilde{C}|},
\end{align}
where $\bar I=(I_R+I_L)/2=|\widetilde{C}|^2+|\widetilde{M}|^2$, and $\phi$ is the relative phase between the $\widetilde{C}$ and $\widetilde{M}$.
The ratio reaches its maximum $2\cos\phi$ at $r=1$, for equal chiral and magnetic amplitudes.
For valinol, $\widetilde{C}$ and $\widetilde{M}$ are nearly in phase for all three components
Their relative phase is independent of $B_0$, with $\cos\phi=0.99$ for $F=1\rightarrow0$ and $0.84$ for $1\rightarrow2$ and $1\rightarrow1$.
Each component reaches its maximum relative difference at a different magnetic field.
The strongest component, $1\rightarrow2$, has the largest chiral amplitude and remains dominated by the chiral contribution over the field range studied ($r=0.1$--$0.4$).
Its relative difference increases almost linearly, from 28~\% to 119~\%.
The weaker $1\rightarrow0$ component already reaches $r\approx0.9$ at $B_0=2$~mT.
Destructive interference then nearly suppresses $I_L$, yielding $\Delta I/\bar I=197~\%$.
At sufficiently high fields, the magnetic contribution dominates, and the relative difference decreases approximately as $1/B_0$.
Because $|\widetilde{M}|$ scales with $B_0$ and $|\widetilde{C}|$ with $E_\text{dc}$, the amplitude ratio $r$, and hence the relative intensity difference, can be tuned by varying either field.

The sign of the intensity difference does not depend on the field switch-off time.
For $\tau_\text{f} = 20..100$~ns, the $R$ enantiomer produces the stronger signal at $+B_0$ for all three hyperfine components, so the assignment of the absolute configuration does not require precise knowledge of the ramp shape.
The magnitude of the relative difference, however, increases with $\tau_\text{f}$.
For the strongest $1\rightarrow 2$ component at $B_0=2$~mT, it rises from 6~\% at $\tau_\text{f} = 10$~ns to 28~\% at 100~ns.
The chiral amplitude $\widetilde{C}$ changes little, whereas the magnetic amplitude $\widetilde{M}$ grows as $B_0$ acts on the coherence for longer and becomes more closely aligned in phase with $\widetilde{C}$.
Spectra and intensities for the different switch-off times are provided in the supplementary material.

The enantioselectivity of this scheme can be understood as a diastereomeric relationship between a truly chiral molecule and a field geometry containing a falsely chiral electric-magnetic combination.
At leading order, the interference term contains the rotational field invariant $|\mathbf{E}_1|^2(\mathbf{E}_\text{dc}\cdot\mathbf{B}_0)$, where $\mathbf{E}_1$ is the microwave amplitude vector.
This pseudoscalar is odd under both spatial inversion and time reversal, reflecting the false chirality of collinear electric and magnetic fields~\cite{Barron_IsrJChem61_2021}.
The time ordering supplies additional asymmetry.
The microwave pulse prepares a coherent nonequilibrium superposition of the rotational states $0_{0,0}$ and $1_{1,1}$ with time-odd dynamical components, and the collinear static fields $\mathbf{E}_\text{dc}\parallel\mathbf{B}_0$ act on this prepared state during and after the pulse, enabling an enantioselective response.
The time-odd dynamics of the prepared state can therefore combine with the time-odd field factor to generate parity-odd and time-even contributions with the symmetry of a truly chiral influence~\cite{Kishine_IsrJChem62_2022}.
This interpretation is consistent with Barron's symmetry framework, which permits absolute enantioselectivity under a falsely chiral influence in nonequilibrium processes~\cite{Barron_CPL135_1987}.

% For a fixed pulse sequence, the four combinations of molecular handedness and magnetic-field orientation give
% \begin{equation}\label{eq:diastereomers}
% \renewcommand{\arraystretch}{1.3}
% \begin{array}{c|c|c}
% \text{Configuration} & \mu_Y(t) & I(\nu) \\ \hline
% (R,+B_0) & C+M  & |\widetilde C+\widetilde M|^2 \\
% (L,+B_0) & -C+M & |\widetilde C-\widetilde M|^2 \\
% (R,-B_0) & C-M  & |\widetilde C-\widetilde M|^2 \\
% (L,-B_0) & -C-M & |\widetilde C+\widetilde M|^2.
% \end{array}
% \end{equation}
% Reflection in the excitation plane relates $(R,+B_0)$ to $(L,-B_0)$, and $(L,+B_0)$ to $(R,-B_0)$.
% Within each mirror-related pair, the dipole signals differ by an overall sign and therefore have identical intensities.
% The two pairs are diastereomerically related and can have different intensities.
% At $B_0=0$, the magnetic contribution vanishes, recovering the conventional M3WM relation: the enantiomeric signals differ only by a $\pi$ phase shift and have identical intensities, $I_R=I_L=|\widetilde C|^2$.

In summary, our simulations demonstrate quantum interference between the chiral M3WM response, driven by the transition dipole triple product, and an enantiomer-even magnetic response mediated by nuclear hyperfine coupling and the nuclear Zeeman interaction.
Constructive and destructive interference produces different spectral intensities for opposite enantiomers, providing an intensity-based route to assigning absolute configuration.

In a sample with signed enantiomeric excess $ee\in[-1,1]$, the coherent ensemble signal is proportional to $ee\widetilde{C}+\widetilde{M}$.
Its interference contribution is therefore linear in $ee$, in contrast to the conventional M3WM intensity, $ee^2|\widetilde{C}|^2$, which scales quadratically and vanishes rapidly in nearly racemic mixtures.
Because $\widetilde{M}$ remains finite even in a racemic sample, it acts as a built-in local oscillator that  radiates at the same transition frequency and with the same polarization as $\widetilde{C}$.
Its amplitude is controlled by the magnetic field, and its sign reverses with $B_0$.
Taking the intensity difference between opposite fields isolates the interference term $I(\nu,B_0)-I(\nu,-B_0)=4ee\,\text{Re}[\widetilde{C}^*\widetilde{M}]$, while cancelling the $ee^2|\widetilde{C}|^2$ and $|\widetilde{M}|^2$ backgrounds.
This internal reference provides a linear intensity response near racemic composition without phase-sensitive detection and may improve sensitivity to small enantiomeric excesses.
Potential applications include the detection of weak parity violation effects~\cite{Sun_JACS148_2026, Erez_PRX13_2023, Landau_JCP159_2023, Nahrwold_JCP140_2014}, in particular nuclear-spin-dependent contributions~\cite{Blanchard_PRR2_2020, Hao_PRA102_2020}.

\begin{acknowledgments}
We thank Guntram Rauhut and Emil Vogt for carefully reading the manuscript and providing helpful comments
and suggestions.
We also thank Freya Berggötz for providing the initial molecular structure parameters for valinol.
Financial support by the Deutsche Forschungsgemeinschaft (DFG) (project YA~610/5-1) is kindly acknowledged.
\end{acknowledgments}

\bibliography{literature}
\end{document}